\pdfoutput=1
\documentclass[journal]{IEEEtran}
\usepackage{cite}
\usepackage{amsmath}
\usepackage{amsfonts}
\usepackage{amssymb}
\usepackage{bm}
\usepackage{mathrsfs}
\usepackage{mathtools}
\usepackage{amsthm}
\usepackage[algo2e,ruled,vlined]{algorithm2e}
\usepackage{array}
\usepackage{booktabs}
\usepackage{multirow}
\usepackage{makecell}
\usepackage{graphicx}
\usepackage[caption=false,font=normalsize,labelfont=sf,textfont=sf]{subfig}
\usepackage{stfloats}
\usepackage{textcomp}
\usepackage[dvipsnames,table]{xcolor}
\usepackage{colortbl}
\usepackage{pifont}
\usepackage{xspace}
\usepackage{url}
\usepackage[hidelinks]{hyperref}
\newcommand{\sys}{Demurrage\xspace}

\newtheorem{theorem}{Theorem}
\newtheorem{proposition}[theorem]{Proposition}
\newtheorem{definition}[theorem]{Definition}
\newtheorem{assumption}{Assumption}
\theoremstyle{remark}
\newtheorem{observation}{Observation}

\definecolor{newpart}{HTML}{F5C1BD}
\newcommand{\hlnew}[1]{{\setlength{\fboxsep}{1.2pt}\colorbox{newpart}{#1}}}
\newcommand{\AlgPart}[1]{\textcolor{black!55}{\textsc{#1}}}
\SetAlFnt{\footnotesize}
\SetAlgoCaptionSeparator{:}
\SetNlSty{textrm}{\color{black!45}\scriptsize}{}
\SetNlSkip{0.7em}
\SetKwSty{textbf}
\SetFuncSty{textsf}
\SetArgSty{textnormal}
\SetCommentSty{algcmt}
\SetKwComment{tcp}{\textcolor{black!45}{$\triangleright$}\ }{}
\SetKwInput{KwIn}{Input}
\SetKwInput{KwOut}{Output}
\SetKwFunction{FnSlack}{Slack}
\SetKwFunction{FnPrice}{Price}
\SetKwFunction{FnIso}{Iso}
\SetKwFunction{FnGain}{Gain}
\DontPrintSemicolon

\newcommand{\best}[1]{\textbf{#1}}%
\newcommand{\venue}[1]{{\scriptsize\color{gray}[#1]}}
\newcommand{\std}[1]{$_{\pm\text{\scriptsize #1}}$}
\definecolor{crystalblue}{rgb}{0.20,0.40,0.80}

\definecolor{darkgreen}{RGB}{0, 181, 18}
\newcommand{\gain}[1]{$\uparrow$ #1}
\newcommand{\mygreen}[1]{\cellcolor{darkgreen!#1}}

\definecolor{DeltaBg}{HTML}{D4F2D7}
\definecolor{SearchBg}{HTML}{C2E6F5}
\definecolor{AgenticBg}{HTML}{F5C2CC}
\definecolor{MathBg}{HTML}{E6D4F2}
\definecolor{ScienceBg}{HTML}{FBE0BC}

\newcommand{\NumTerminals}{10\xspace}
\newcommand{\NumBaselines}{12\xspace}
\newcommand{\NumMixes}{17\xspace}
\newcommand{\NumSeeds}{three\xspace}

\newcommand{\KneeLearn}{6\xspace}
\newcommand{\KneeLearnOrd}{sixth\xspace}
\newcommand{\InflGui}{1.8$\times$\xspace}
\newcommand{\RecInter}{50\%\xspace}
\newcommand{\KneeQoS}{10\xspace}
\newcommand{\KneeGain}{1.4\xspace}
\newcommand{\OntimeAtTen}{99\%\xspace}
\newcommand{\AirAtKnee}{54\%\xspace}
\newcommand{\KneeQoSBusy}{8\xspace}
\newcommand{\InflRemote}{3.2$\times$\xspace}
\newcommand{\SlowRemote}{13\%\xspace}
\newcommand{\SlowGui}{48\%\xspace}
\newcommand{\SlowOnboard}{24\%\xspace}

\newcommand{\SlopePredErr}{8.0\%\xspace}
\newcommand{\CostShare}{63\%\xspace}
\newcommand{\PriceSpread}{5.8$\times$\xspace}
\newcommand{\SignAgree}{25\xspace}
\newcommand{\MissInt}{0.5\%\xspace}
\newcommand{\MissPol}{15\%\xspace}
\newcommand{\MissExp}{12\%\xspace}
\newcommand{\SpeedPredErr}{2.7\%\xspace}
\newcommand{\PredWorst}{5.6\%\xspace}

\newcommand{\IntPNF}{32\,ms\xspace}
\newcommand{\RecOurs}{80\%\xspace}
\newcommand{\RecBest}{62\%\xspace}
\newcommand{\RecFrozen}{64\%\xspace}
\newcommand{\OptShare}{98\%\xspace}
\newcommand{\InjRank}{0.998\xspace}
\newcommand{\ArmPushFifo}{116\xspace}
\newcommand{\ArmPushOurs}{117\xspace}

\newcommand{\ScaleMissFifo}{27.6\%\xspace}
\newcommand{\ScaleMissHafs}{13.0\%\xspace}
\newcommand{\ScaleMissFrozen}{8.1\%\xspace}
\newcommand{\ScaleMissOurs}{0.9\%\xspace}
\newcommand{\ScaleGapTen}{0.3\xspace}
\newcommand{\ScaleGapTwenty}{2.4\xspace}
\newcommand{\ScaleGapThirty}{7.1\xspace}
\newcommand{\DecideMs}{0.2\,ms\xspace}
\newcommand{\JainLow}{0.92\xspace}
\newcommand{\JainHigh}{0.95\xspace}
\newcommand{\OvhSpeedOurs}{9.4\xspace}
\newcommand{\OvhSpeedFifo}{6.9\xspace}
\newcommand{\OvhCtrl}{1.7\,kB/s\xspace}
\newcommand{\OvhCpu}{9\%\xspace}
\newcommand{\OvhCtrlHafs}{3.3\,kB/s\xspace}
\newcommand{\OvhCpuHafs}{10\%\xspace}
\newcommand{\AirShift}{7.7\xspace}
\newcommand{\ServedTop}{90--97\%\xspace}
\newcommand{\ServedLow}{4--7\%\xspace}
\newcommand{\MixWorst}{18\%\xspace}
\newcommand{\ArmOntimeFifo}{27\%\xspace}
\newcommand{\ArmOntimeOurs}{70\%\xspace}
\newcommand{\ArmSuccFifo}{58\%\xspace}
\newcommand{\ArmSuccOurs}{80\%\xspace}

\newcommand{\AblUniform}{0.40\xspace}
\newcommand{\AblFrozen}{0.50\xspace}
\newcommand{\AblStage}{0.27\xspace}
\newcommand{\AblChunk}{0.39\xspace}
\newcommand{\AblGuard}{0.32\xspace}
\newcommand{\AblLatFull}{32\xspace}
\newcommand{\AblLatGuard}{41\,ms\xspace}
\newcommand{\AblEvents}{0.50\xspace}
\newcommand{\AblHints}{0.14\xspace}
\newcommand{\AblGate}{0.35\xspace}
\newcommand{\AblLatGate}{70\,ms\xspace}
\newcommand{\MainLead}{0.55\xspace}
\newcommand{\SensFloor}{8.98\xspace}
\newcommand{\SensGuard}{0.36\xspace}
\newcommand{\SensChunk}{0.39\xspace}
\newcommand{\SensStep}{0.38\xspace}
\newcommand{\CondGainDefault}{20\%\xspace}
\newcommand{\CondGainHarsh}{22--32\%\xspace}
\newcommand{\CondDeltaFifo}{58.7\xspace}
\newcommand{\CondDeltaOurs}{49.6\xspace}
\newcommand{\CondLatOurs}{32--48\,ms\xspace}
\newcommand{\CondLatBest}{38--58\,ms\xspace}
\newcommand{\CondSaveRecv}{16.8\%\xspace}
\newcommand{\CondSaveHigh}{18.6\%\xspace}
\newcommand{\MixGuiOurs}{9.44\xspace}
\newcommand{\MixEmbOurs}{9.24\xspace}
\newcommand{\MixGuiRef}{8.85\xspace}
\newcommand{\MixEmbRef}{8.62\xspace}
\newcommand{\InfOurs}{47.2\xspace}
\newcommand{\InfFifo}{47.2\xspace}
\newcommand{\CelLat}{38\,ms\xspace}
\newcommand{\InterLat}{40\,ms\xspace}
\newcommand{\InterVla}{107.3\xspace}
\newcommand{\FifoVla}{76.8\xspace}
\newcommand{\DynGapOurs}{1.6\xspace}
\newcommand{\DynGapHafs}{7.5\xspace}
\newcommand{\DynShare}{94\%\xspace}
\newcommand{\RecOursOne}{71\%\xspace}
\newcommand{\RecHafsOne}{55\%\xspace}
\newcommand{\RecFrozenOne}{43\%\xspace}
\newcommand{\GuardItems}{14{,}987\xspace}
\newcommand{\IsoTenLow}{8.12\xspace}
\newcommand{\IsoTenHigh}{9.44\xspace}
\newcommand{\IsoRef}{7.45--8.85\xspace}
\newcommand{\IsoLead}{0.6\xspace}
\newcommand{\IsoSeven}{6.25--6.93\xspace}
\newcommand{\IsoFour}{3.63--4.00\xspace}
\newcommand{\IsoShare}{81\%\xspace}
\newcommand{\IsoShareOff}{92\%\xspace}
\newcommand{\IsoDropRange}{0.8--1.2\xspace}
\newcommand{\RecHafs}{54\%\xspace}
\newcommand{\AomATen}{6.2\xspace}
\newcommand{\FifoATen}{6.9\xspace}
\newcommand{\GuiGainFifo}{1.8$\times$\xspace}
\newcommand{\CelVla}{84.7\xspace}
\newcommand{\OursVla}{68.1\xspace}
\newcommand{\TieWorst}{1.4\%\xspace}
\newcommand{\OursShareMin}{86\%\xspace}

\begin{document}
\bstctlcite{IEEEexample:BSTcontrol}

\title{Policy-Drift-Aware Cognitive Scheduling of Self-Improving Agents for Shared Wi-Fi Networks}
\author{Beining~Wu,~\IEEEmembership{Member,~IEEE,}
        Zihao~Ding,~\IEEEmembership{Member,~IEEE,}
        and~Jun~Huang,~\IEEEmembership{Senior~Member,~IEEE}%
\thanks{This work has been submitted to the IEEE for possible publication. Copyright may be transferred without
notice, after which this version may no longer be accessible.}%
\thanks{Beining Wu, Zihao Ding, and Jun Huang are with the Department of
Electrical Engineering and Computer Science, South Dakota State University, Brookings, SD 57007, USA.\protect\\
E-mail: \{Wu.Beining, Zihao.Ding\}@jacks.sdstate.edu,\protect\\ Jun.Huang@sdstate.edu}}

\maketitle

\begin{abstract}
Self-improving agents act at the edge and learn in the cloud, so their interaction, experience, and policy
traffic share one wireless link. On one 802.11ac access point, each agent beyond the \KneeLearnOrd adds less
than half of what it learns alone, the \emph{learning knee}, while \OntimeAtTen of interaction stays on time
with ten agents.
Existing schedulers order this traffic by arrival, class, or age, fixing in advance a delay cost that differs
by up to \PriceSpread across flows and agent types and changes over training.
We price delay by policy drift: a late sample is worth less because the policy has moved on, and the loss is
settled when the item misses the loop event that consumes it. We design \sys, a cognitive access-point
scheduler that perceives slack and loop events, learns this price online, and decides by it what
to send and when to push a policy.
The price predicts the knee, and the group speedup within \SpeedPredErr on average. On a ten-terminal testbed,
\sys recovers \RecOurs of the learning the link costs, against \RecBest for the strongest of \NumBaselines
baselines, and reaches \OptShare of an offline optimum, at a 95th-percentile interaction latency of \IntPNF.
\end{abstract}


\section{Introduction}
\label{sec:intro}

\begin{figure}[t]
\centering
\includegraphics[width=\columnwidth]{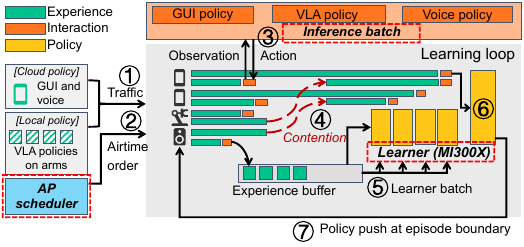}
\caption{The learning loop on a shared AP.}
\label{fig:loop}
\end{figure}

Self-improving agents learn from their own deployment, each adapting to its own device, user, and task
\cite{Wu2026IPCCC,Wu2026ARXIVCrystalMem,Wu2026NEURIPSWS,Wu2026ARXIVWeights,Wu2026ARXIVREBASE}.
Graphical user interface (GUI) agents on phones,
vision-language-action (VLA) policies on robot arms, and voice agents act at the edge, send experience to a
learner in the cloud, and receive new policies (Fig.~\ref{fig:loop}). Such learning loops now run across
deployed robot fleets and through cloud--edge channels \cite{Wang2026CORL,Pan2026ARXIV,Zang2026RSS}, and a phone
can return policy corrections over Wi-Fi \cite{Fang2026CORL}. The learner side already treats the data of the
loop as perishable: asynchronous trainers cap the version gap of each update \cite{Fu2025NEURIPS}, bound the
staleness of rollouts \cite{Gao2026OSDI}, and reweight late samples \cite{Zhang2026ICLR}. The shared wireless
link that carries the loop has not caught up. It still orders interaction, experience, and policy traffic by
arrival, traffic class, or age, and each of these rules fixes what a second of delay costs before training
starts.

What a second of delay on a shared link costs the learning loop has not been measured. Our measurements on one
shared 802.11ac access point (AP) show that the link takes most of the learning of newly added agents before
interaction starts to miss its deadlines (Fig.~\ref{fig:knee}). Each added terminal brings learning but also takes airtime. Its experience
and policy blocks delay the data of other agents, and late data are worth less to the learner because the
policy has moved on. The \emph{learning knee}, as we call it, is the group size past which each added agent adds
less than half an agent of learning. Latency and learning also disagree: the agent whose interaction waits longest is
not the one that learns slowest, and what a second of delay costs changes with the agent type and over training
(Fig.~\ref{fig:profile}). A scheduler that serves the loop therefore has to see what a late
item costs the learner. Class-based schedulers, such as first-in first-out (FIFO) queues, 802.11 enhanced
distributed channel access (EDCA), and strict interaction priority \cite{Kong2004JSAC,Inan2009TCOM}, protect
interaction deadlines but cannot tell which late block hurts learning. Age-based schedulers, which minimize the
Age of Information (AoI) or bound a version gap \cite{Kadota2018TON,Delfani2026INFOCOM}, charge delay by a cost of age
that is set before training starts. Staleness control at the learner \cite{Fu2025NEURIPS,Gao2026OSDI}
acts after the data arrive and cannot change when they arrive. Three pieces are missing: a price that the
learner itself measures, a clock set by the loop's events, and one arbiter that compares the three flows by
that price. Loop events are the moments at which the loop consumes an item, such as the end of an episode or
the learner's next batch.

Related work covers these pieces separately. Asynchronous trainers handle stale data at the learner
\cite{Fu2025NEURIPS,Gao2026OSDI,Song2026NEURIPS,Zhang2026ICLR,Zhang2026ICML}. Learning-aware network schedulers
each handle one flow of the loop: model updates \cite{BaganalKrishna2026PACMNET,Ye2026SOSP}, interaction frames
under deadlines \cite{Lee2027NSDI}, or sample and experience uploads \cite{Akcin2025CORL,Wu2026IPCCC};
federated schedulers pick which devices upload \cite{Shi2021TWC,Chang2024TCCN}; and the closest rules serve
interaction first and move bulk data in bounded chunks \cite{Deng2023IOTJ,Yu2026ARXIV}. Freshness metrics order
updates by age or by their value to a controller \cite{Kadota2018TON,Delfani2026INFOCOM,Lei2026TCCN,Wu2026COMST}.
The trainers act on the learner side of the link, the schedulers see one flow at a time or rank flows by a fixed
rule, and the freshness metrics have no notion of policy drift. So the knee stays where class- and age-based
schedulers leave it.

We present \sys\footnote{In shipping, \emph{demurrage} is the charge for each day a vessel is held beyond the
time agreed for loading.}, a cognitive scheduler that runs at the AP and prices delay by policy drift. It has
two parts, and each needs the other. First, \emph{drift pricing} turns what the learner already measures into a
price for every queued item. A learner that clips its policy-gradient updates knows which share of the samples
of a given age it can still use. An item's price is the fraction of its samples that become unusable per second
of waiting while the policy drifts. The charge is settled at the loop event the item must meet: a late
interaction item stalls its agent, a late policy block leaves a robot on its old policy for one more episode,
and a late experience block waits for the next batch. Second, \emph{cognitive scheduling} perceives the rate of
each terminal and the loop event of each item at the AP. It learns online how fast the data of each agent type
lose their use, when the events will come, and what airtime is worth. In every scheduling slot it decides which
item to send, how large a chunk to cut, and when to push a policy. Each slot costs one sort of the queue, with no
offline training. Strict interaction priority remains only as a guard for deadlines.

This paper makes three contributions.
\begin{itemize}
\item We find, on a testbed of \NumTerminals terminals sharing one 802.11ac AP, that the learning knee
of a mixed group lies at \KneeLearn agents while interaction meets its deadlines up to \KneeQoS agents: ten
agents learn only as fast as \OvhSpeedFifo would alone. Latency and learning disagree: remote VLA waits
\InflRemote longer and learns \SlowRemote slower, while GUI agents learn \SlowGui slower.
\item We explain the knee by pricing delay with policy drift and settling the price at loop events. The price
that the learner measures places the knee at its measured size and predicts the group speedup and the change in
learning speed under injected delay with mean errors of \SpeedPredErr and \SlopePredErr.
\item We build \sys, a cognitive scheduler that perceives, learns, and decides at the AP. Against \NumBaselines
baselines, it recovers \RecOurs of the learning that the link costs ten agents and reaches \OptShare of an
offline optimum; the strongest baseline recovers \RecBest, and \sys with its price frozen offline \RecFrozen.
No learning knee remains within the testbed, and the 95th-percentile interaction latency stays at \IntPNF.
\end{itemize}

The rest of this paper is organized as follows. Section~\ref{sec:related} reviews related work,
Section~\ref{sec:model} presents the system model and measures the learning knee, Section~\ref{sec:price}
prices delay by policy drift, Sections~\ref{sec:design} and~\ref{sec:eval} present and evaluate \sys, and
Section~\ref{sec:conclusion} concludes the paper.

\section{Related Work}
\label{sec:related}

\subsection{Learning Loops at the Edge}

A self-improving agent learns from its own deployment: it acts at the edge, and a learner sends back new
policies. One line of work takes this loop out of the laboratory. \emph{LWD}~\cite{Wang2026CORL} runs
reinforcement learning across deployed robot fleets; \emph{USER}~\cite{Zang2026RSS} learns policies online
through cloud--edge channels; \emph{SOP}~\cite{Pan2026ARXIV} post-trains vision-language-action (VLA) models
from a fleet; \emph{RoboPocket}~\cite{Fang2026CORL} collects policy corrections from a phone over Wi-Fi; and
\emph{MobileRL}~\cite{Xu2026ICLR} trains mobile graphical user interface (GUI) agents online. These systems move
the loop toward deployed devices and shared links.

A second line handles stale data at the learner. \emph{AReaL}~\cite{Fu2025NEURIPS} caps the version gap of
asynchronous training; \emph{RollArt}~\cite{Gao2026OSDI} bounds staleness in disaggregated agentic training;
\emph{ECHO-2}~\cite{Song2026NEURIPS} runs rollouts over wide-area links under a staleness budget;
\emph{GEPO}~\cite{Zhang2026ICLR} reweights samples to offset the policy lag that latency causes; and
\emph{GAS}~\cite{Zhang2026ICML} sets staleness budgets by task difficulty.

A third line decides what an agent keeps from its own experience. \emph{CrystalMem}~\cite{Wu2026ARXIVCrystalMem}
demotes memory entries through fidelity states when the memory budget shrinks and rebuilds capability when it
grows back; \emph{ERRAND}~\cite{Wu2026NEURIPSWS} rechecks remembered knowledge under an action budget;
component routing~\cite{Wu2026ARXIVWeights} sends each part of a GUI agent's
experience into its context or its weights; and \emph{REBASE}~\cite{Wu2026ARXIVREBASE} keeps the experience held
on the device and in the cloud coherent across app updates. A review~\cite{Wu2026TNSE} covers continual learning
in edge AI. Across these lines, the network is a given: none of these systems schedules it, and none asks what
a second of delay costs the loop.

\subsection{Learning-Aware Network Scheduling}

On the network side, one family schedules a single flow of the loop. \emph{Shesha}~\cite{BaganalKrishna2026PACMNET}
merges or replaces model updates in the switch and measures their staleness by Age of Model;
\emph{TensorHub}~\cite{Ye2026SOSP} moves policy weights to rollout workers; \emph{HAFS}~\cite{Lee2027NSDI} meets
the frame deadlines of agent-augmented calls and orders the bulk transfers by Johnson's rule; \emph{DUAL}~\cite{Akcin2025CORL} picks the samples each robot
uploads; and \emph{CURATOR}~\cite{Wu2026IPCCC} decides which experience an on-device agent shares under memory
and uplink budgets. None weighs the three flows of a loop against each other on one link.

Federated learning trains one model across many edge devices, and a survey~\cite{Duan2023COMST} covers its
combination with edge computing toward ubiquitous intelligence in 6G. Wireless federated learning supports
vehicular platooning with resource-aware control~\cite{Wu2026TON}; game-theoretic schemes organize collaborative
learning in vehicular networks assisted by unmanned aerial vehicles (UAVs)~\cite{Ding2025IPCCC,Ding2026TAAS}; and time-to-target orchestration
schedules same-scene multimodal federated edge learning~\cite{Tchalla2026ARXIV}. Multimodal and continual
variants turn missing modalities into faster training~\cite{Wu2026IoTJ}, merge the encoder of each sensor only
among the devices that carry it~\cite{Okolo2026ARXIV}, resolve spurious isolation in federated multimodal
continual learning~\cite{Wu2026TMM}, and follow the lifecycle of the devices in mobile autonomous
systems~\cite{Wu2026TMC} and planetary exploration~\cite{Wu2026ICDCS}. Federated unlearning removes a
contribution after training: with sensitivity awareness and information freshness in mobile edge
computing~\cite{Ding2026ICDCS}, for mobile autonomous systems~\cite{Ding2026MNET}, across
modalities~\cite{Ding2026ARXIVEASE}, along the knowledge lineage of mutual distillation~\cite{Ding2026ARXIVHERD},
from operational symptoms in vehicular networks~\cite{Ding2026ARXIVATONE}, and for quantum data through
classical shadows~\cite{Ding2026ARXIVSHADE}; a channel knowledge map built from crowdsourced uplink pilots
likewise forgets faulty measurements~\cite{Ding2026ARXIVSWEEP}. In these settings, many devices contribute to one
shared model in rounds. Here, one learner improves many agents, and their interaction, experience, and policies
cross the link at the same time.

Closest to ours, a few methods use learning signals to share one link among several flows or devices.
\emph{COORP}~\cite{Deng2023IOTJ} sends one bulk learning flow at a time over Wi-Fi and yields to predicted
control packets; \emph{CEL}~\cite{Yu2026ARXIV} serves interaction first and moves bulk data in bounded chunks;
federated schedulers select devices within a latency budget~\cite{Shi2021TWC} or by update
staleness~\cite{Chang2024TCCN}; importance-aware scheduling picks the users whose data matter most to the
learner and values the data by model uncertainty at upload time~\cite{Liu2021TCCN}; and
\emph{TiLP}~\cite{Ding2026JSAC} plans federated split learning over wireless edge networks with a digital twin. We compare against the strongest of them. None
measures what a late item
still costs the learner or settles that cost at loop events. Cognitive networks observe network conditions,
learn from them, and act~\cite{Thomas2005DYSPAN}, and learning now makes many such decisions: a transformer
allocates resources in multi-carrier non-orthogonal multiple access systems~\cite{Dong2026TCCN}; federated,
accelerated learning plans UAV trajectories~\cite{Wu2025WASA}, including in communication systems assisted by
reconfigurable intelligent surfaces~\cite{Huang2025TMC}; and
reinforcement learning plans energy-aware coverage paths~\cite{Wu2025RACS}, solves cooperative output regulation
for multi-agent systems without a model~\cite{Wu2023MPE}, and defends mobile edge computing in a Stackelberg
security game~\cite{Ding2026ICNC}. \sys extends what is observed to the state of the learner.

\subsection{Information Freshness and Link Measurement}

Information freshness offers another way to order updates. Kadota~\textit{et al.}~\cite{Kadota2018TON}
minimize the Age of Information (AoI) of broadcast updates; version AoI~\cite{Delfani2026INFOCOM} counts
versions instead of seconds; Age of Loop~\cite{DeSantAna2021PIMRC} ages a closed control loop as a whole; AoI
also guides resource management for smart health~\cite{Wu2023ACCESS} and federated digital twins for real-time
healthcare~\cite{Wu2026MNET}; the value of information~\cite{Lei2026TCCN} rates a message by its worth to a
controller; a survey~\cite{Wu2026COMST} organizes these metrics; and multi-agent reinforcement learning schedules
Wi-Fi channel access~\cite{Yu2026TCCN}. Age penalties can be non-linear~\cite{Sun2017TIT} and scheduled by a Whittle index for general
functions of age~\cite{Tripathi2024TON}, and deadline-constrained scheduling guarantees each client a share of
packets delivered on time~\cite{Hou2009INFOCOM}. In each case the cost of age or the deadline is given in advance.
Task-oriented communication instead weighs data by the task that consumes them, deciding what collaborative
perception~\cite{Fang2025JSAC} and edge video analytics~\cite{Fang2025TON} transmit, and multi-agent predictive
coding learns who, what, and when to communicate for a shared spatial memory~\cite{Fang2025ARXIV}.
Pricing by policy drift takes the cost from the learner as training proceeds, settles it at loop events, and
compares the three flows in one unit.

Measurement studies characterize the links these loops cross. An analysis of 802.11 enhanced distributed
channel access (EDCA)~\cite{Inan2009TCOM} models contention under load; \emph{Law}~\cite{Shen2026NSDI} and
\emph{BLADE}~\cite{Guo2026NSDI} measure Wi-Fi latency tails; \emph{Offload or Overload}~\cite{Pohland2026ARXIV}
profiles several robots offloading inference over one Wi-Fi~6 access point; and a study of VLA
workloads~\cite{Jung2027ASPLOS} finds that remote round trips leave observations stale. Analyses of other links
and devices cover energy harvesting in device-to-device networks with simultaneous wireless information and
power transfer by stochastic geometry~\cite{Xing2025ACR} and a fault-tolerant, energy-efficient network switch built on quantum-based
nano-communication~\cite{Pan2023SCIS}. These works characterize latency, throughput, energy, or inference
success, not how fast a group learns, so a learning knee before deadline misses stays invisible.

\section{System Model and Measurement}
\label{sec:model}

This section measures what the shared link costs the learning loop: on one access
point (AP), the link takes most of the learning of newly added agents before interaction
starts to miss its deadlines. We model the loop, describe how we measure its speed, and define the knee
the measurements reveal.

\subsection{System Model}
\label{sec:sysmodel}

We consider $N$ terminals that share one Wi-Fi AP. Terminal $i$ runs a
self-improving agent of type $k(i)$: a graphical user interface (GUI) agent on a
phone, a vision-language-action (VLA) policy on a robot arm, or a voice agent
(Fig.~\ref{fig:loop}). Interaction messages travel up and down at every step,
experience travels up after each episode, and policy blocks carry new versions down.
Each agent adapts its own policy, a low-rank adapter or an action expert, from its own
experience, so terminals affect one another only through the link.
In the cloud, the learner and policy server run on AMD Instinct MI300X GPUs. The
receiver decodes the arriving observation streams, and inference sessions waiting on
the link hold high-bandwidth memory (HBM). The three flows compete for airtime
at the AP, and interference and link rates vary how much data it carries. We call
this cycle the \emph{learning loop} and the moments at which it consumes an item its
\emph{loop events}.

\begin{table}[t]
\centering
\caption{Notation.}
\label{tab:notation}
\begin{tabular}{ll}
\toprule
Symbol & Meaning \\
\midrule
$N$, $A(N)$, $v_i(N)$ & agents on one AP; group speedup; speed of $i$ \\
$N_L$, $N_Q$ & learning knee; QoS knee \\
$k(i)$, $w_i$ & agent type of terminal $i$; its weight \\
$g_i$, $\bar{u}_i$ & sample rate of $i$; mean usability on arrival \\
$\delta_i$, $d_i$, $q_i(\delta)$ & interaction delay; deadline; sample discount \\
$\epsilon$, $\zeta$ & miss bound; guard threshold \\
$\hat{R}_i$, $\rho_i$ & effective rate of $i$; its airtime share \\
$x$, $L_x$ & queued item; its remaining size \\
$a_x$, $n_x$ & age of $x$; samples it carries \\
$e$, $\hat{t}_e$ & next loop event of $x$; its predicted time \\
$s_x$, $V_x$ & slack of $x$ before $e$; value settled at $e$ \\
$\hat{u}_k(\tau)$, $\gamma$ & usability of type-$k$ data at age $\tau$; forgetting \\
$\hat{E}_i$, $\Delta t_i$, $T_b$ & next episode and policy lag of $i$; batch interval \\
$C_x(\Delta)$, $c_x$ & cost of waiting $\Delta$; price $C_x(\Delta)/\Delta$ \\
$\lambda$, $\eta$, $\phi$ & airtime price; step size; usable airtime \\
\bottomrule
\end{tabular}
\end{table}

Table~\ref{tab:notation} lists the notation. Let $x$ denote a queued item (an interaction
message, an experience block, or a policy block) with remaining size $L_x$, age $a_x$, and $n_x$ samples. It must meet
its next loop event $e$ at the predicted time $\hat{t}_e$ and travels at the
effective rate $\hat{R}_i$ of its terminal $i$. Terminal $i$ generates samples at
rate $g_i$, and a mean share $\bar{u}_i$ of them is still usable when they reach the
learner. Its interaction delay $\delta_i$ has a deadline $d_i$ and discounts its samples
by $q_i(\delta_i)$: an agent that waits for every action, as a GUI agent does, samples more slowly with each
second of delay, and an action buffer hides the delay until it runs out. The terminal demands an airtime share
$\rho_i$. In
each slot, a scheduler at the AP decides which item to send and how much of it. With
$w_i$ weighting the agent type of terminal $i$, the AP-side problem maximizes the
weighted rate of usable samples within the usable airtime $\phi$ while each terminal
misses its deadline with probability at most $\epsilon$:
\begin{equation}
\begin{aligned}
\max\;\; & \sum_{i} w_i g_i q_i(\delta_i) \bar{u}_i \\
\mathrm{s.t.}\;\; & P(\delta_i > d_i) \le \epsilon\;\;\forall i,\quad \sum_{i} \rho_i \le \phi.
\end{aligned}
\label{eq:problem}
\end{equation}

Schedulers deployed today come in two classes. \emph{Class-based} schedulers, such
as first-in first-out (FIFO) queues, 802.11 enhanced distributed channel access
(EDCA) \cite{Kong2004JSAC,Inan2009TCOM}, strict interaction priority, and static airtime
slots, fix a priority or a share per traffic class, so the queue position of an item
depends only on its flow. \emph{Age-based} schedulers serve the oldest update first, as
Age of Information (AoI) \cite{Kadota2018TON} and Age of Model
\cite{BaganalKrishna2026PACMNET} do, or bound staleness by a version gap
\cite{Delfani2026INFOCOM,Fu2025NEURIPS} or a fixed push period \cite{Pan2026ARXIV}.
The two classes have one structural property in common. Each fixes the cost of a
second of delay in advance, as a priority, a weight, or a function of age that stays the same through training,
so neither can tell whether a late item is still usable or still meets its loop event.

\begin{definition}[Loop events]
\label{def:events}
The loop event of an item is the moment the loop consumes it: for an interaction
message, when the action buffer of the terminal runs out (remote VLA, voice) or at once
(GUI, whose agent waits for every action); for an experience block, at the next batch of the
learner; and for a policy block, at the next episode boundary of the receiving
terminal. An item that misses its event is consumed at the next one of the same kind.
\end{definition}

\subsection{Measurement Method and Testbed}
\label{sec:method}

\begin{figure}[t]
\centering
\includegraphics[width=\columnwidth]{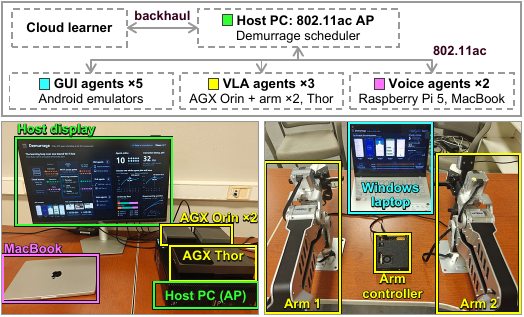}
\caption{The testbed. Top: topology. Bottom: two views of the hardware.}
\label{fig:testbed}
\end{figure}

To measure what the shared link costs learning, we pair every mixed run with solo
references. A solo reference runs one agent of the same type and task alone on the same
AP. Half of its final success rate sets the target of that type, and its wall-clock time
to that target is the ideal on this link.
Definition~\ref{def:knee} sums the learning
speeds of a mix relative to these references and defines two knees; we read both from
the same learning runs. Traffic-only runs, which generate the three flows without
training, measure the interaction latency of Fig.~\ref{fig:profile}(b). An AP-side
capture splits the delay of each item into queueing, airtime, and retransmissions.
Interaction latency is the time an interaction item spends on the link, read from this
capture and pooled over the interaction items of a group; it excludes inference. Only
Fig.~\ref{fig:knee}(c) reports the round trip of a GUI step, which includes cloud inference.
Learning speed and latency are thus recorded separately in the same runs, so the
observations below can test whether the two agree.

The testbed (Fig.~\ref{fig:testbed}) has \NumTerminals terminals on one 802.11ac
AP, a host PC with its wireless card in AP mode. Five Android emulators on a Windows laptop run GUI
agents; two Jetson AGX Orin 64\,GB boards with HighTorque Panthera-HT arms and a Jetson
AGX Thor 128\,GB run VLA policies on board or through remote inference; a Raspberry Pi~5
and a MacBook run voice agents. GUI agents learn AndroidWorld-style app tasks
\cite{Rawles2025ICLR}, and voice agents learn spoken service dialogues in the style of $\tau^2$-bench
\cite{Barres2025ARXIV}. VLA policies learn
LIBERO-style manipulation \cite{Liu2023NEURIPS} in on-device simulation whose camera frames
cross the link, while the physical arms generate real traffic. The checker of each benchmark decides whether an
episode succeeds. The AP host
captures every frame and, in the delay-injection runs, adds the delay. The \NumMixes configurations cover each agent type alone with one to five
terminals and the mixed group at $N = 2, 4, \ldots, 10$, all with the default FIFO / EDCA
queues of the AP under office-hours interference; the mixed group repeats with added
background traffic. The mixed group of ten has five GUI agents, two on-board VLA policies,
one remote VLA policy, and two voice agents, and smaller groups keep this type mix as closely as their size
allows. Learning runs use \NumSeeds seeds, traffic-only runs repeat five
times for 30\,min, and tables report the mean and standard deviation over seeds.

\subsection{The Learning Knee}
\label{sec:knee}

Adding agents to one AP makes learning a shared resource: each terminal adds learning and
takes airtime. If terminals cost each other nothing while the AP had airtime to spare,
the group would learn $N$ times as fast as one agent until the AP saturated and
deadlines slipped. Performance engineering calls the load at which more input stops
yielding more output a \emph{knee}. Here the knee is the group size past which the link
takes more than half of what each added agent would learn alone. $A(N)$ can bend twice,
for learning and for deadlines, and the gap between the bends shows how early learning
falls behind.

\begin{definition}[Group speedup and knees]
\label{def:knee}
For a mix of $N$ agents, let $v_i(N)$ be the learning speed of agent $i$, the inverse of
its wall-clock time to the target. The group speedup is
\begin{equation}
A(N) = \sum_{i=1}^{N} v_i(N) / v_i(1).
\label{eq:speedup}
\end{equation}
The learning knee $N_L$ is the smallest $N$ past which each added agent raises $A(N)$ by
less than one half. The quality-of-service (QoS) knee $N_Q$ is
the smallest $N$ at which some agent type
misses its interaction deadline with probability above $\epsilon = 5\%$.
\end{definition}

$A(N)$ equals $N$ only when sharing the link costs learning nothing, and both knees come
from the same runs, so they compare directly.

We run the \NumMixes learning configurations in the office channel and repeat the five mixed sizes in
the busy channel, with \NumSeeds seeds each, and measure interaction latency again in traffic-only runs.
Two patterns stand out.

\begin{figure}[t]
\centering
\includegraphics[width=\columnwidth]{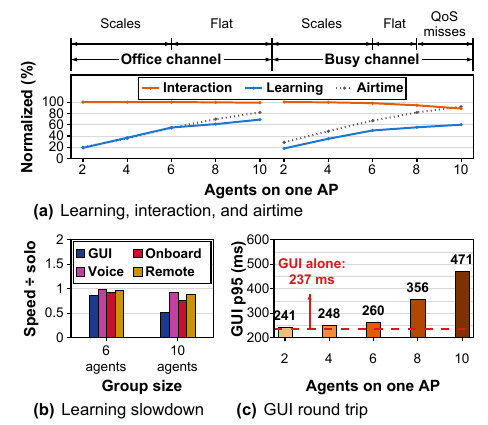}
\caption{The learning knee comes before the QoS knee. Scales: each added agent adds at least half an agent of
learning; Flat: less, while interaction stays on time; QoS misses: over 5\% of interaction items are late.
Learning: group speedup $A(N)$ as a share of ten agents learning alone. Airtime: share of airtime in use at the
AP.}
\label{fig:knee}
\end{figure}

\begin{observation}[The learning knee comes first]
\label{obs:knee}
After the first \KneeLearn agents, the link takes more than half of what each added agent would
learn alone, in both channels: the next four agents raise $A(N)$ by at most \KneeGain, and in the office
channel ten agents learn only as fast as \OvhSpeedFifo would alone. Interaction stays on time longer. With ten agents in the office channel,
\OntimeAtTen of the interaction items meet their deadlines, and the QoS knee of the busy channel lies at
\KneeQoSBusy agents. At the learning knee, the AP uses \AirAtKnee of its airtime in the office channel.
See Fig.~\ref{fig:knee}.
\end{observation}

\begin{figure*}[t]
\centering
\subfloat[Learning alone vs.\ mixed]{\includegraphics[width=0.245\textwidth]{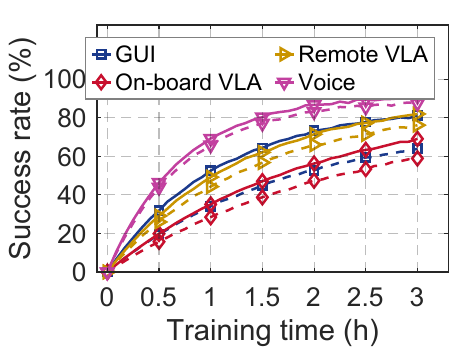}}\hfill
\subfloat[Interaction latency]{\includegraphics[width=0.245\textwidth]{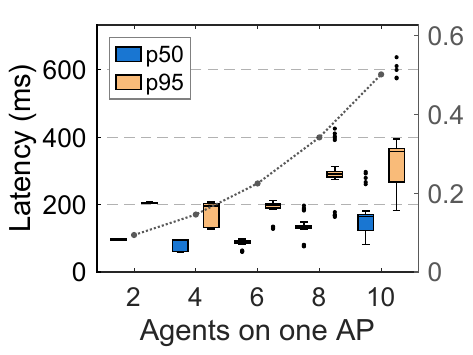}}\hfill
\subfloat[Latency vs.\ learning]{\includegraphics[width=0.245\textwidth]{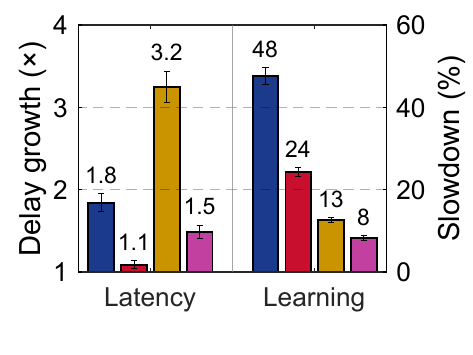}}\hfill
\subfloat[Missed loop events]{\includegraphics[width=0.245\textwidth]{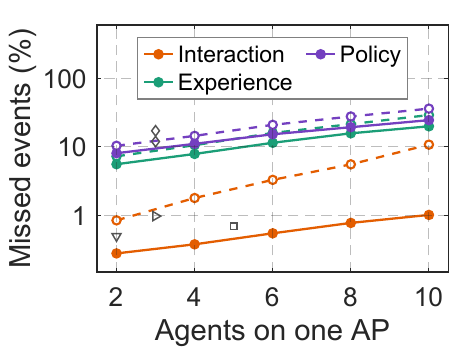}}
\caption{The learning loop on one AP under first-in first-out (FIFO) queuing (seed means). (a) Solid: alone; dashed:
in the mixed group of ten. (b) Dotted, right axis: how many policy versions old the arriving experience is. (c) Ten
agents against alone, colors as in (a); for on-board VLA, the delay of its policy blocks. (d) Blocks that miss their
loop event and interaction items that miss their deadline, on a log axis; solid: office channel, dashed: busy channel,
gray: single-type groups.}
\label{fig:profile}
\end{figure*}

\begin{observation}[Latency and learning disagree]
\label{obs:disagree}
The agents whose interaction is delayed most are not the ones that learn slowest. With ten agents, the
interaction latency of remote VLA grows \InflRemote, yet its learning speed drops by only \SlowRemote, because
it acts from buffered action chunks. GUI agents wait for every action: their latency grows \InflGui and their
learning speed drops by \SlowGui. On-board VLA sends no interaction over the link and still learns \SlowOnboard
slower, because its policy and experience blocks arrive late.
See Figs.~\ref{fig:knee}(b) and~\ref{fig:profile}(c).
\end{observation}

The cause lies in the loop event that consumes each item. A wait costs nothing until the item is late for
its event: an action buffer covers the wait of an interaction item, an experience block has until the next
batch, and a policy block until the episode boundary. A GUI agent has no buffer, so every second its action
waits is a second without samples. At the learning knee, \MissPol of the policy blocks and \MissExp of the
experience blocks miss their loop events, while only \MissInt of the interaction items miss their deadline
(Fig.~\ref{fig:profile}(d)). The next section turns this pattern into a price.

\section{Pricing Delay by Policy Drift}
\label{sec:price}

\begin{figure}[t]
\centering
\includegraphics[width=\columnwidth]{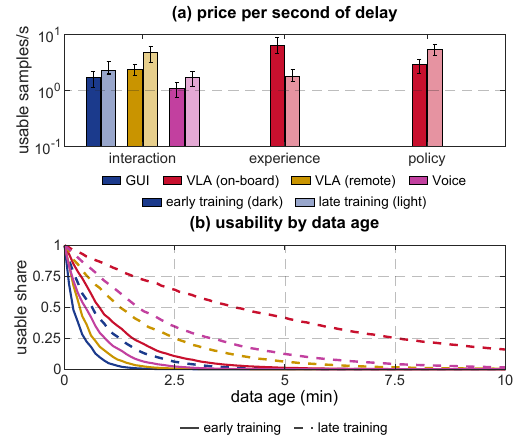}
\caption{Where the price comes from. (a) Price of one second of delay by flow and agent type, early and late in
training, with one agent alone as 1; the experience and policy prices are those of on-board VLA. (b) Usability
against sample age.}
\label{fig:pricesrc}
\end{figure}

We define the cost of delay per queued item and its next loop event: the usable samples the learner loses when
the item arrives late. We model one access point (AP) over one scheduling slot. A sample becomes less usable as
the policy drifts away from the version that generated it. Delay is therefore \emph{priced by policy drift}: a
wait costs the usability its samples lose while the policy drifts. The cost has two parts: the drift that
accrues while an item waits, and a settlement when it misses its loop event (Fig.~\ref{fig:pricesrc}).

\subsection{The Price of Waiting}
\label{sec:pricedef}

\begin{definition}[Usability]
\label{def:usability}
To compare data across ages, we define the usability $\hat{u}_k(\tau)$ as the share of type-$k$ samples of
age $\tau$ that a learner update can still use. The age of a sample counts from the release of the policy that
generated it. For a clipped policy-gradient update, we measure $\hat{u}_k(\tau)$ as the share of samples whose
importance ratio stays inside the clipping range.
\end{definition}

\begin{definition}[Cost of waiting and price]
\label{def:price}
To turn usability into a scheduling signal, we define three quantities for an item $x$ of terminal $i$ at time
$t$. Its slack
\begin{equation}
s_x = \hat{t}_e - t - L_x/\hat{R}_i
\label{eq:slack}
\end{equation}
is the time left before $e$ once $x$ has been sent. A further wait of $\Delta$ costs it
\begin{equation}
C_x(\Delta) = V_x P(s_x < \Delta) + n_x\big[\hat{u}_k(a_x) - \hat{u}_k(a_x+\Delta)\big]
\label{eq:cost}
\end{equation}
usable samples, weighted as in \eqref{eq:problem}, where $V_x$ is the value settled if $x$ misses $e$, beyond the
drift already charged, and the probability is over the error of $\hat{t}_e$. Its price is $c_x = C_x(\Delta)/\Delta$ for a wait of one slot,
in usable samples per second.
\end{definition}

Each flow settles at its own loop event (Definition~\ref{def:events}). An interaction item that misses its
event stalls the agent, and $V_x$ counts the samples lost in the stall. The stall lasts as long as the item is
late, so the item of a GUI agent, which is due at once, is charged for its whole wait. A policy block that misses the episode
boundary leaves terminal $i$ on its old policy for one more episode of predicted length $\hat{E}_i$. Each of
the $\hat{E}_i g_i$ samples of that episode comes from a policy $\Delta t_i$ older, and $V_x$ counts the
usability lost. An
experience block that misses a batch waits $T_b$ for the next one, and $V_x$ counts the usability lost by its
samples meanwhile, plus the update lost if the learner idles. Between events, only the drift term of
\eqref{eq:cost} accrues; it is what an age-based rule would charge, and it is small. The price therefore climbs
as the slack runs out: arriving early saves little, and arriving late costs the whole of $V_x$.

\subsection{What the Price Predicts}
\label{sec:predict}

We take the learning speed of an agent as proportional to its rate of usable samples,
$g_i q_i(\delta_i)\bar{u}_i$. With $w_i$ set to the inverse of that rate in the solo run, the objective of
\eqref{eq:problem} is the group speedup $A(N)$; the tests below check this choice on the measured runs. The
prediction uses two assumptions.

\begin{assumption}[Monotone usability]
\label{asm:monotone}
For every agent type $k$, the usability $\hat{u}_k(\tau)$ does not increase with the age $\tau$.
\end{assumption}

Each update moves the policy further from older versions, and a larger share of older samples falls outside
the clipping range. In practice, $\hat{u}_k$ falls with age.

\begin{assumption}[Serial airtime]
\label{asm:serial}
The AP serves one item at a time, at the effective rate of its terminal, and the costs of waiting add across
items. Learner idle time shared by several late blocks is charged to the first of them.
\end{assumption}

\begin{proposition}[Learning knee]
\label{prop:knee}
Price every queued item at the next loop event it can still meet. Under
Assumptions~\ref{asm:monotone}--\ref{asm:serial}, adding a terminal $j$ raises the objective of
\eqref{eq:problem} if and only if
\begin{equation}
w_j g_j q_j(\delta_j) \bar{u}_j > \sum_{x} C_x\big(\Delta_x(j)\big).
\label{eq:knee}
\end{equation}
Here, $\Delta_x(j)$ is the extra wait that the airtime of $j$ adds to an item $x$ of another terminal, and the
sum runs over the items sent per second. Adding a terminal never raises the objective by more than the left
side of \eqref{eq:knee}.
\end{proposition}

\begin{proof}
Fix the scheduler and the arrivals of the other terminals. Adding $j$ contributes its own term, the left side
of \eqref{eq:knee}, to \eqref{eq:problem}. By Assumption~\ref{asm:serial}, $j$ reaches the other terminals
only through airtime, so each item $x$ of another terminal is sent $\Delta_x(j)$ later and is otherwise
unchanged. Since $x$ is priced at an event still within reach, Definition~\ref{def:price} charges this wait
$C_x(\Delta_x(j))$ and no settlement that $x$ had already lost. Assumption~\ref{asm:serial} adds these losses,
so the objective changes by the left side of \eqref{eq:knee} minus its right side, which is positive exactly
when \eqref{eq:knee} holds. Assumption~\ref{asm:monotone} makes every loss nonnegative, so the change never
exceeds the left side.
\end{proof}

Condition~\eqref{eq:knee} binds well before the AP saturates. The deadline constraint of \eqref{eq:problem}
fails only at the quality-of-service (QoS) knee, but the right side of \eqref{eq:knee} also counts the waits
that break no deadline: those of experience and policy blocks, and those of the actions that a GUI agent waits
for. Group learning therefore falls behind while interaction still meets its deadlines, which is the order of the
two knees in Observation~\ref{obs:knee}. With one agent alone counted as one, Definition~\ref{def:knee} places
the learning knee at the group size from which the right side of \eqref{eq:knee} leaves a newcomer a net gain
below one half. A
scheduler can change which items wait but cannot empty the right side, because the airtime of a newcomer
delays whatever is queued behind it.
The measurements agree. At \KneeLearn agents, the next agents to join cost the others \CostShare of the
usable samples they bring.

Class-based and age-based scheduling keep only part of the price. A class-based scheduler charges one constant
price per flow, and an age-based scheduler charges a cost of age that is given in advance and settles
nothing at events. When usability differs by agent and changes with the training stage, both charge the airtime
of a newcomer to the wrong items.
In Fig.~\ref{fig:pricesrc}(a), the price of one second of delay differs by up to \PriceSpread across
flows and agent types within one stage, and their order changes over training: the most costly item to delay is
an experience block of on-board VLA early and a policy block late.
The proof uses only serial service and additive costs, so the same price applies to any shared link that
serves the three flows one item at a time, such as the wide-area uplink from the site to the cloud.

\begin{figure}[t]
\centering
\subfloat[Delay injection]{\includegraphics[width=0.495\columnwidth]{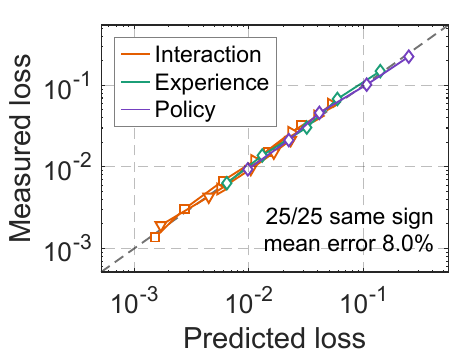}}\hfill
\subfloat[Predicted speedup]{\includegraphics[width=0.495\columnwidth]{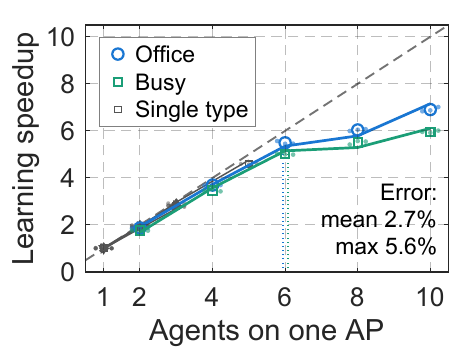}}
\caption{The price predicts the learning loop. (a) Learning speed lost per unit of injected delay, predicted
against measured on log axes; one line per flow and agent type, dots: seeds, markers as in
Fig.~\ref{fig:profile}(a). (b) Lines: predicted; open markers: measured; dots: seeds; dashed: linear speedup;
dotted: predicted knees.}
\label{fig:predict}
\end{figure}

\subsection{Testing the Prediction}
\label{sec:test}

Figure~\ref{fig:predict} tests the price on the measured runs in two ways.

Panel (a) injects delay into one flow of a solo agent at a time and compares the learning speed lost
per unit of delay with the loss predicted from the measured prices. Across the \SignAgree configurations,
predicted and measured losses have a rank correlation of \InjRank and differ by \SlopePredErr on average. The
price ranks the flows as the measurements do.

Panel (b) tests Proposition~\ref{prop:knee} on the 22 measured configurations. The prices are measured on
the solo and delay-injection runs only, so no learning outcome of a mixed run enters the prediction. With the
weights normalized so that one agent alone counts as one, summing the gains of \eqref{eq:knee} agent by agent
predicts $A(N)$ within \SpeedPredErr on average and \PredWorst at most, and it places the knee at
\KneeLearn agents in both channels, where it is measured. The two tests tie
Proposition~\ref{prop:knee} to the runs.

The AP therefore has three tasks. It must sense the slack of every item and the loop event ahead of it,
because the cost jumps at that event. It must learn the price online, because usability and event times change
as training proceeds (Fig.~\ref{fig:pricesrc}). It must decide by one price for all three flows, with a
guard for interaction deadlines, because \eqref{eq:knee} charges every wait in the same unit. These three tasks
define the design of \sys.

\section{\sys Design}
\label{sec:design}

\subsection{Overview}
\label{sec:overview}

\begin{figure*}[t]
\centering
\includegraphics[width=\textwidth]{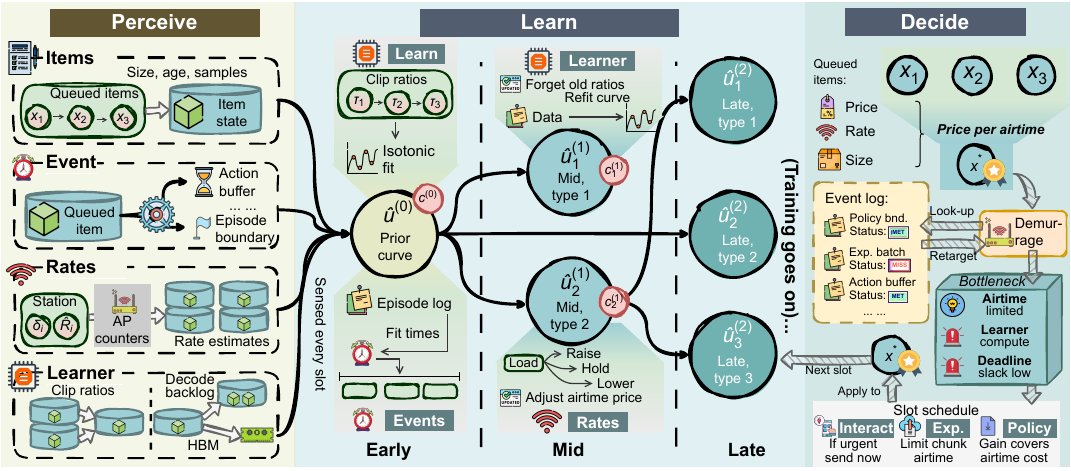}
\caption{The \sys scheduler.}
\label{fig:scheduler}
\end{figure*}

The price sets three requirements: sense the slack and the loop event of every item, learn the price online,
and decide by that price under a guard for interaction deadlines. \sys meets them with one control loop at the
access point (AP) (Fig.~\ref{fig:scheduler}) that runs once per scheduling slot in three steps.
\emph{Perceive} records the slack of every queued item and the loop event it must meet; \emph{Learn} keeps the
usability curves, the event times, and the airtime price current; and \emph{Decide} picks the item to send,
the size of the chunk, and the moment to push a policy. Every slot reduces to one service index,
\begin{equation}
x^{\star} = \operatorname*{arg\,max}_{x}\; c_x \hat{R}_i / L_x ,
\label{eq:index}
\end{equation}
where $c_x$ is the price of Definition~\ref{def:price}, $\hat{R}_i$ is the effective rate of the terminal $i$
of item $x$, and $L_x$ is its remaining size. Strict priority has no term in \eqref{eq:index} and is kept only
as the guard for interaction items whose slack falls below a threshold $\zeta$.

\subsection{Perceiving Slack and Loop Events}
\label{sec:perceive}

Observation~\ref{obs:disagree} showed that what a wait costs depends on the loop event of the item. Perception therefore follows every queued item to the event it must meet.

Each item $x$ carries its flow, remaining size $L_x$, age $a_x$, sample count $n_x$, next loop event $e$ with
predicted time $\hat{t}_e$, and terminal rate $\hat{R}_i$, from which \eqref{eq:slack} gives its slack $s_x$.
Terminals and the learner send event hints over a light control channel, namely the remaining action buffer,
the expected end of an episode, and the time of the next batch; without a hint, \sys infers the boundary from
the traffic: the start of an experience upload marks the end of an episode, and the intervals between past batches
predict the next one. Two receiver signals from the learner complete the record. A decoder backlog of $b$ seconds delays the
loop event of a queued frame, $\hat{t}_e \leftarrow \hat{t}_e + b$, which raises its slack and lowers its price.
Inference sessions waiting for observations occupy high-bandwidth memory (HBM), and their pressure
$p \in [0, 1]$ adds $\kappa p g_i$, with a constant $\kappa$, to the price of the interaction items that these
sessions wait for. The guard uses the slack, and the index uses the price.

Sending an item spends airtime now to protect usable samples later. Serving $x$ now avoids its cost of waiting,
which accrues at the price $c_x$ per second, and occupies $L_x/\hat{R}_i$ seconds of airtime. The index in
\eqref{eq:index} divides the first by the second, as weighted shortest-processing-time scheduling does. The
airtime constraint in \eqref{eq:problem} couples the items; its Lagrangian is separable across items and
charges each of them $\lambda$ per second of airtime, where $\lambda$ is the multiplier of
$\sum_i \rho_i \le \phi$. A policy push of $S$ bytes is therefore worth its airtime only when the usable
samples it recovers exceed $\lambda S / \hat{R}_i$. We call $\lambda$ the \emph{airtime price} (Decide panel
of Fig.~\ref{fig:scheduler}).

\subsection{Learning the Price Online}
\label{sec:learn}

Proposition~\ref{prop:knee} prices every queued item by its usability, so \sys keeps the estimate of
$\hat{u}_k$ current online.

After each update, the learner reports, for every age bucket $\tau$, the share $r_k(\tau)$ of type-$k$ samples
whose importance ratio stays inside the clipping range. For the flow-matching vision-language-action (VLA)
policies, the Flow-SDE recipe \cite{Chen2025ARXIV} gives each action chunk a likelihood, and the ratio is taken
over the whole chunk. \sys folds each report into the curve,
\begin{equation}
\hat{u}_k \leftarrow \mathrm{Iso}\big((1-\gamma)\,\hat{u}_k + \gamma\, r_k\big),
\label{eq:usability}
\end{equation}
where $\gamma$ is the forgetting factor and $\mathrm{Iso}$ projects onto curves that do not increase with age
(Assumption~\ref{asm:monotone}). Early in training the policy drifts fast and the curve falls steeply; later
it flattens, and forgetting lets the curve follow the stage. After the curve changes, each report reduces the
gap between the estimate and the new curve to at most $1-\gamma$ of its size, since the projection never widens
it; when the reports carry a bounded error, the gap settles within that error. The estimate is transparent: it reads only
importance ratios that the learner already computes and counters that the AP already keeps.

The second estimate covers the clock of the loop. \sys keeps the distributions of episode lengths per
terminal and of batch intervals at the learner, updated from recent samples; they give $\hat{t}_e$ and the
chance of missing an event. The airtime price moves by one dual subgradient step per update window,
\begin{equation}
\lambda \leftarrow \max\!\big(0,\; \lambda + \eta\,(\textstyle\sum_i \rho_i - \phi)\big),
\label{eq:lambda}
\end{equation}
where $\eta$ is the step size, $\rho_i$ is the airtime share that terminal $i$ demands, namely the share it
used in the last window plus its backlog, and $\phi$ is the airtime target, a fixed fraction of the time that
neighboring networks leave free. Together with the share of time the learner
waits for data, $\lambda$ shows where the loop is bound: on airtime, on learner compute, or on interaction
deadlines.

\subsection{Deciding by Price}
\label{sec:decide}

Proposition~\ref{prop:knee} assumes that every item still counts toward its event. The Decide step handles
the items that cannot.

The guard comes first. An interaction item with a hard deadline, namely an action chunk of a remote VLA
policy with the frame it needs, or a request or reply of a voice agent, is sent at once when its slack falls
below $\zeta$. All other items are served in decreasing order of \eqref{eq:index}. A policy block takes effect
only when it arrives in full, so its index uses the remaining size, and a block close to completion moves up.
The two rules split the work: the guard holds the interaction deadlines, and the price orders everything
else.

Large blocks are cut into chunks whose airtime is at most $\zeta/2$, and a chunk is preempted only at its
boundary. A policy push goes out only when its settlement value $V_x$, the usable samples that the new version
recovers, reaches $\lambda S/\hat{R}_i$ for a chunk of $S$ bytes. An item that can no longer meet its event is charged at the next event of the same kind
(Definition~\ref{def:events}), so it stops drawing airtime for a missed event. Chunking therefore turns one
large block into a sequence of small decisions, each of which the guard can interrupt.

Two guarantees follow.

\begin{proposition}[Interaction guard]
\label{prop:guard}
If rate estimates hold, an interaction item whose slack on arrival is at least $\zeta$ meets its deadline
whenever the other items that share the guard band with it need at most $\zeta/2$ of airtime in total.
\end{proposition}
\begin{proof}
Chunks are never preempted, and each occupies at most $\zeta/2$ of airtime. The guard fires when the slack of
the item reaches $\zeta$. The item then waits for at most one chunk in flight and for the other guarded items,
at most $\zeta$ in total, so it leaves with nonnegative slack. With correct rate estimates, nonnegative slack at
sending means arrival by the deadline.
\end{proof}

\begin{proposition}[Price order]
\label{prop:order}
Suppose that the AP serves one item at a time (Assumption~\ref{asm:serial}) and that no queued item crosses
its loop event within the scheduling window, so that every price is constant over it. Then serving the items in
decreasing $c_x \hat{R}_i/L_x$ minimizes the total price paid over the window.
\end{proposition}
\begin{proof}
The total price paid is $\sum_x c_x F_x$, where $F_x$ is the completion time of $x$. Take two adjacent items
$x$ and $y$, of terminals $i$ and $j$, served in this order although $c_x \hat{R}_i/L_x < c_y \hat{R}_j/L_y$.
Swapping them leaves all other completion times unchanged and changes the total by
$c_x L_y/\hat{R}_j - c_y L_x/\hat{R}_i < 0$. Repeated swaps sort the sequence, which is Smith's rule for
weighted completion time.
\end{proof}

The index has the form of the generalized $c\mu$ rule~\cite{VanMieghem1995AAP}, the marginal cost of delay
times the service rate, with the marginal cost measured at the learner.
As an item nears its loop event, the settlement term of \eqref{eq:cost} raises its price slot by slot, so the
same index moves it forward before the event, and the guard covers interaction deadlines. In the main
comparison this rule reaches \OptShare of the offline optimum. Each slot sorts the queue once, $O(n\log n)$ for
$n$ queued items, without training or an external solver, which is light enough to run on the AP.

\subsection{Implementation}
\label{sec:impl}

\begin{algorithm2e}[t]
\caption{One Scheduling Slot of \sys}
\label{alg:sched}
\KwIn{queue $\mathcal{Q}$; rates $\hat{R}_i$; learner reports $r_k$; guard $\zeta$; step $\eta$}
\KwOut{one chunk to send; updated $\hat{u}_k$ and $\lambda$}
\AlgPart{perceive, every slot}\;
\nl\ForEach{item $x \in \mathcal{Q}$}{
  \nl update $L_x$, $a_x$, $n_x$ and the event $e$ with $\hat{t}_e$\tcp*[r]{hints or traffic}
  \nl\lIf{$x$ cannot meet $e$}{$e \leftarrow$ next event of its kind}
  \nl $s_x \leftarrow$ \FnSlack{$x$}; \ \hlnew{$c_x \leftarrow$ \FnPrice{$x, e$}}\tcp*[r]{\eqref{eq:slack}, \eqref{eq:cost}}
}
\BlankLine
\AlgPart{learn, per report and per window}\;
\nl\lIf{the learner reports $r_k$}{$\hat{u}_k \leftarrow$ \FnIso{$(1-\gamma)\hat{u}_k + \gamma r_k$}\tcp*[f]{\eqref{eq:usability}}}
\nl $\lambda \leftarrow \max\big(0, \lambda + \eta(\sum_i \rho_i - \phi)\big)$\tcp*[r]{\eqref{eq:lambda}}
\BlankLine
\AlgPart{decide, every slot}\;
\nl\lIf{an interaction item $x$ has $s_x < \zeta$}{\KwRet{$x$}}
\nl\hlnew{$x^{\star} \leftarrow \arg\max_x c_x \hat{R}_i / L_x$}\tcp*[r]{\eqref{eq:index}}
\nl\If{$x^{\star}$ is a policy block and $V_{x^{\star}} < \lambda S / \hat{R}_i$}{
  \nl hold the push; $x^{\star} \leftarrow$ next item in the order\;
}
\nl\KwRet{a chunk of $x^{\star}$ with airtime at most $\zeta/2$}\;
\end{algorithm2e}

\sys runs at the AP, in its driver or on a Linux box beside it, keeps one queue per station, and prices both
directions. A light agent on each terminal mirrors its queue to the AP: it reports every new item with its
flow, size, sample count, and loop event over the control channel, holds experience blocks, and uploads only
the bytes that the AP grants. The AP prices these reported items like its own downlink items and issues grants
in index order, at most two at a time, so chunking and the guard act on the uplink as on the downlink.
Interaction items are never held; they contend in the voice access category of Wi-Fi Multimedia (WMM), and the
channel-access delay of an upload is part of the measured rate $\hat{R}_i$. Perceive hooks the queues, the
control channel, and the learner readouts; Learn refits the usability curves after each learner update and
moves $\lambda$ once per update window; Decide runs every slot. Per item, the AP stores the flow, remaining
size, age, sample count, and loop event with its predicted time.

We build on 802.11ac, the last Wi-Fi generation in which the AP cannot schedule the uplink at the MAC. Trigger-based
uplink in 802.11ax and restricted target wake time in 802.11be schedule the uplink at the MAC; the same index
then selects the stations to trigger, and the application-layer grants are no longer needed.

Taken together, \sys turns airtime scheduling into pricing by policy drift. Usability curves measured by the
learner value each item by what its delay costs the loop; online estimates of loop events and of the airtime
price keep that value current; and one sort per slot spends airtime where the price is highest, under a guard
for interaction deadlines.

\section{Evaluation}
\label{sec:eval}

\subsection{Experimental Setup}
\label{sec:setup}

\textit{1) Workloads and Protocol:}
We evaluate on the testbed of Fig.~\ref{fig:testbed} with three agent types in four roles:
graphical user interface (GUI) agents on Android, vision-language-action (VLA) policies on board,
VLA policies served remotely, and voice agents. An inference-only group, which runs the same
tasks without a learner, is a control group with nothing to learn. Every method schedules the
same mixes at the same access point (AP) under the same airtime accounting. Success rates are
logged every five minutes over the episodes of that window, times to target are interpolated between log points, and the main
comparison runs the mixed group of ten under office-hours interference and with added background
traffic. Unless a table states otherwise,
numbers aggregate \NumSeeds seeds.

\textit{2) Comparison Methods:}
We compare \sys with \NumBaselines baselines, grouped as in Table~\ref{tab:main}.
\textit{(i) Wi-Fi defaults:} first-in first-out (FIFO) queues under 802.11 enhanced distributed
channel access (EDCA) \cite{Inan2009TCOM}; all agent traffic in an AI access category between the
video and best-effort categories (AC\_AI) \cite{Wilhelmi2026ARXIV}; and static airtime slots.
\textit{(ii) Agent-traffic rules:} strict interaction priority; CEL's rules \cite{Yu2026ARXIV},
which serve interaction first and move bulk data in bounded chunks; and HAFS-style deadline
scheduling with Johnson's rule \cite{Lee2027NSDI}.
\textit{(iii) Freshness:} Age of Information (AoI) minimization \cite{Kadota2018TON}, Age of
Model \cite{BaganalKrishna2026PACMNET}, a version-gap bound \cite{Fu2025NEURIPS}, and a fixed
push period \cite{Pan2026ARXIV}.
\textit{(iv) Learning-aware:} COORP \cite{Deng2023IOTJ} and federated-learning device scheduling
\cite{Shi2021TWC} adapted to one learner. Each baseline runs on the AP host
through its native knob. We also run \sys with a frozen price, whose usability curves and event times are
calibrated offline and never updated, which separates the price from its online learning. An offline optimum
replays each run with every arrival and loop event known in advance and takes the order of service with the
highest group speedup; no scheduler in Table~\ref{tab:main} exceeds it.

\textit{3) Evaluation Metrics:}
We report the measures of Definition~\ref{def:knee}: the wall-clock time each agent type takes
to reach its target, the group speedup $A(10)$ of the mixed group, and its learning knee $N_L$.
From $A(10)$ we derive the share of the learning lost under FIFO that a method recovers,
$(A(10) - A_F)/(10 - A_F)$, where $A_F$ is the group speedup under FIFO.
For interaction, we report the p95 latency on the link and the share of items that miss their deadline.
Times are in minutes and latencies in milliseconds. Three meters cover the cost of scheduling:
control-channel traffic, AP CPU load, and decision time per slot.

\textit{4) Implementation Details:}
The learner and policy server of each run occupy one node with eight AMD Instinct MI300X GPUs.
GUI agents
use Qwen3-VL-4B \cite{Bai2025ARXIV} and voice agents Qwen3-4B \cite{Yang2025ARXIV}, each agent with
its own low-rank adapter; VLA policies use $\pi_0$ \cite{Black2025RSS}, whose action expert is
trained. All agents learn online with group relative policy optimization (GRPO)
\cite{Shao2024ARXIV}, and the VLA policies take the Flow-SDE recipe of $\pi_{\texttt{RL}}$
\cite{Chen2025ARXIV}. Inference runs in vLLM \cite{Kwon2023SOSP} on ROCm. Each learning run lasts
3\,h. Table~\ref{tab:setup} lists the settings of the runs.

\begin{table}[t]
\centering
\caption{Settings of the runs: interaction deadline $d_i$ (s), size and period of the experience and policy blocks, batch interval $T_b$ (s), and the parameters of \sys.}
\label{tab:setup}
\footnotesize
\setlength{\tabcolsep}{4.2pt}
\renewcommand{\arraystretch}{1.12}
\begin{tabular}{l|c|c|c|c}
\toprule
\textbf{Agent type} & $d_i$ & \textbf{Experience} & \textbf{Policy} & $T_b$ \\
\midrule
GUI & 1 & 3.5\,MB\,/\,20\,s & -- & 8 \\
VLA (on-board) & -- & 18\,MB\,/\,30\,s & 22\,MB\,/\,30\,s & 40 \\
VLA (remote) & 1 & 6\,MB\,/\,25\,s & -- & 10 \\
Voice & 1 & 1.2\,MB\,/\,15\,s & -- & 6 \\
\midrule
\multicolumn{5}{l}{$\zeta = 60$\,ms; chunk airtime 10\,ms; $\eta = 0.05$; $\gamma = 0.8$;} \\
\multicolumn{5}{l}{$\phi$: 0.95 of the free airtime; $\lambda$ updated every 1\,s;} \\
\multicolumn{5}{l}{at most 2 uplink grants; 40\,MHz channel.} \\
\bottomrule
\end{tabular}
\end{table}

\subsection{Main Comparison}
\label{sec:main}

\begin{table*}[t]
\centering
\caption{Main comparison on the testbed (ten agents on one AP, three seeds): wall-clock time to the target success per agent type under office-hours interference (Off.) and with added background traffic (BG), in minutes (mean$\pm$std over seeds), and for the mixed group the speedup $A(10)$, the interaction p95 latency (ms) and the learning knee $N_L$. Alone is one agent on the AP by itself; Alone divided by a row gives the learning speed of each type relative to solo, which $A(10)$ sums over the ten agents in the office channel. The best value in each baseline family is \underline{underlined}. The \colorbox{DeltaBg}{Rec.}\ column is the share of the learning lost under FIFO that a row recovers (\%). \sys{} (frozen price) keeps the price of its offline calibration.}
\label{tab:main}
\footnotesize
\setlength{\tabcolsep}{2.6pt}
\renewcommand{\arraystretch}{1.12}
\begin{tabular}{l|cc|cc|cc|cc|ccc|c}
\toprule
& \multicolumn{2}{c|}{\cellcolor{SearchBg}\textbf{GUI}} & \multicolumn{2}{c|}{\cellcolor{MathBg}\textbf{VLA (on-board)}} & \multicolumn{2}{c|}{\cellcolor{AgenticBg}\textbf{VLA (remote)}} & \multicolumn{2}{c|}{\cellcolor{ScienceBg}\textbf{Voice}} & \multicolumn{3}{c|}{} & \\
\cmidrule(lr){2-3}\cmidrule(lr){4-5}\cmidrule(lr){6-7}\cmidrule(lr){8-9}
\textbf{Method} & \textbf{Off.} & \textbf{BG} & \textbf{Off.} & \textbf{BG} & \textbf{Off.} & \textbf{BG} & \textbf{Off.} & \textbf{BG} & $A(10)\,\uparrow$ & \textbf{p95}$\,\downarrow$ & $N_L\,\uparrow$ & \textbf{Rec.} \\
\midrule
Alone & 40.9 & 46.6 & 58.5 & 67.4 & 46.1 & 52.5 & 29.3 & 33.5 & -- & -- & -- & -- \\
{\color{gray}\textit{Offline optimum}} & {\color{gray}\textit{41.9}\std{2.1}} & {\color{gray}\textit{53.6}\std{0.8}} & {\color{gray}\textit{64.8}\std{2.7}} & {\color{gray}\textit{79.9}\std{3.6}} & {\color{gray}\textit{47.6}\std{1.2}} & {\color{gray}\textit{60.0}\std{0.9}} & {\color{gray}\textit{30.4}\std{0.6}} & {\color{gray}\textit{38.3}\std{1.4}} & {\color{gray}\textit{9.58}} & {\color{gray}\textit{30}} & {\color{gray}\textit{$\geq$10}} & {\color{gray}\textit{87}} \\
\midrule
FIFO / EDCA & 76.5\std{2.5} & 101.9\std{4.0} & 76.8\std{3.6} & 100.9\std{3.7} & \underline{53.3\std{3.0}} & \underline{68.6\std{4.6}} & \underline{31.6\std{2.2}} & \underline{40.7\std{1.9}} & 6.92 & 360 & 6 & 0 \\
All AI in AC\_AI & 62.3\std{1.9} & 83.7\std{1.4} & 85.7\std{3.8} & 116.1\std{4.1} & 56.8\std{2.1} & 73.7\std{2.1} & 34.4\std{1.0} & 44.0\std{2.0} & 7.17 & 336 & 7 & \mygreen{5}8 \\
Static slots & \underline{55.0\std{1.9}} & \underline{72.9\std{3.5}} & \underline{75.3\std{1.3}} & \underline{99.2\std{3.6}} & 55.6\std{2.1} & 70.7\std{2.9} & 33.8\std{1.0} & 43.3\std{2.1} & \underline{7.83} & \underline{152} & \underline{$\geq$10} & \mygreen{18}30 \\
\midrule
Interaction first & 45.9\std{2.2} & 59.7\std{0.9} & 107.3\std{4.5} & 140.9\std{6.6} & 48.1\std{1.4} & 61.2\std{2.1} & \underline{30.2\std{1.3}} & \underline{38.6\std{0.5}} & 8.45 & 40 & 7 & \mygreen{30}50 \\
CEL rules~\venue{arXiv'26} & \underline{44.8\std{0.5}} & \underline{58.4\std{0.8}} & \underline{84.7\std{0.7}} & \underline{108.7\std{1.0}} & \underline{48.0\std{1.1}} & \underline{61.0\std{1.8}} & 30.6\std{0.8} & 38.9\std{0.8} & \underline{8.82} & \underline{38} & \underline{$\geq$10} & \mygreen{37}62 \\
HAFS-style~\venue{NSDI'27} & 46.8\std{1.3} & 61.3\std{1.0} & 86.1\std{3.2} & 110.9\std{3.6} & 48.6\std{2.4} & 62.2\std{0.8} & 30.8\std{1.2} & 39.1\std{1.7} & 8.58 & 97 & \underline{$\geq$10} & \mygreen{32}54 \\
\midrule
AoI minimization & 64.3\std{2.6} & 87.0\std{2.8} & 92.4\std{2.1} & 127.0\std{1.6} & \underline{51.4\std{2.2}} & \underline{66.0\std{1.2}} & \underline{31.5\std{1.6}} & \underline{40.7\std{1.7}} & 7.20 & \underline{57} & 7 & \mygreen{6}9 \\
Age-of-Model~\venue{PACMNET'26} & 74.0\std{1.6} & 100.3\std{3.6} & 105.5\std{1.4} & 147.7\std{2.2} & 61.2\std{1.4} & 80.6\std{2.0} & 36.9\std{1.8} & 48.1\std{1.5} & 6.22 & 205 & 7 & $-$23 \\
Version-gap bound & 63.5\std{1.6} & 85.5\std{3.7} & 84.1\std{1.6} & 114.6\std{5.7} & 57.4\std{2.7} & 75.0\std{3.0} & 34.7\std{0.8} & 44.6\std{1.3} & 7.10 & 364 & 7 & \mygreen{4}6 \\
Fixed push period & \underline{60.4\std{2.1}} & \underline{81.1\std{1.5}} & \underline{82.2\std{3.5}} & \underline{111.4\std{3.5}} & 55.7\std{1.2} & 72.0\std{1.9} & 34.0\std{1.7} & 43.9\std{1.8} & \underline{7.36} & 293 & \underline{$\geq$10} & \mygreen{9}14 \\
\midrule
COORP~\venue{IoTJ'23} & \underline{45.7\std{2.0}} & \underline{59.8\std{1.2}} & 86.2\std{1.4} & \underline{110.2\std{4.4}} & \underline{47.7\std{1.0}} & \underline{61.6\std{2.3}} & \underline{30.3\std{1.3}} & \underline{38.7\std{0.6}} & \underline{8.73} & \underline{42} & \underline{$\geq$10} & \mygreen{35}59 \\
FL scheduling (adapted) & 62.2\std{2.9} & 82.1\std{2.8} & \underline{83.3\std{3.1}} & 112.8\std{4.2} & 56.0\std{0.7} & 72.4\std{1.6} & 34.3\std{1.6} & 44.1\std{1.4} & 7.22 & 60 & 7 & \mygreen{6}10 \\
\midrule
\sys{} (frozen price) & 45.2\std{0.5} & 58.3\std{0.8} & 78.4\std{0.8} & 100.1\std{1.2} & 48.3\std{1.1} & 61.5\std{1.2} & 30.7\std{0.5} & 38.9\std{1.1} & 8.88 & 50 & $\geq$10 & \mygreen{38}64 \\
\rowcolor{crystalblue!10}
\textbf{\sys{} (Ours)} & \textbf{42.8\std{0.9}} & \textbf{55.0\std{0.9}} & \textbf{68.1\std{1.1}} & \textbf{84.2\std{1.9}} & \textbf{48.2\std{1.6}} & \textbf{60.4\std{2.1}} & \textbf{30.6\std{1.5}} & \textbf{38.7\std{1.9}} & \textbf{9.37} & \textbf{32} & \textbf{$\geq$10} & \mygreen{48}\textbf{80} \\
\bottomrule
\end{tabular}
\end{table*}

\begin{figure*}[t]
\centering
\includegraphics[width=0.825\textwidth]{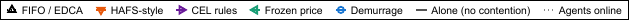}\\[-1.2em]
\subfloat[GUI agents]{\includegraphics[width=0.245\textwidth]{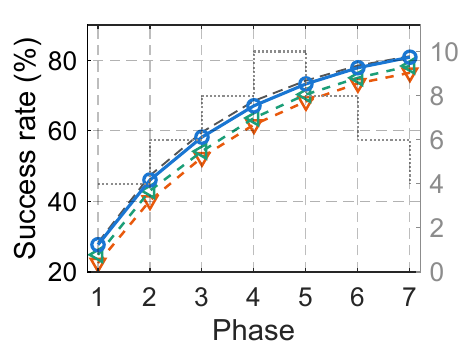}}\hfill
\subfloat[On-board VLA]{\includegraphics[width=0.245\textwidth]{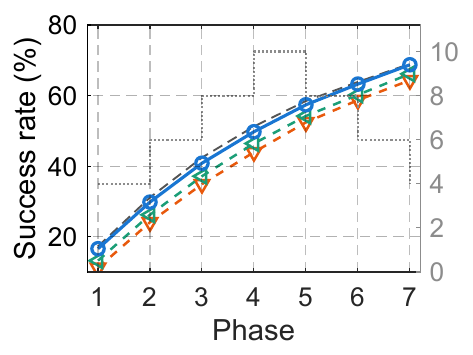}}\hfill
\subfloat[Group speedup]{\includegraphics[width=0.245\textwidth]{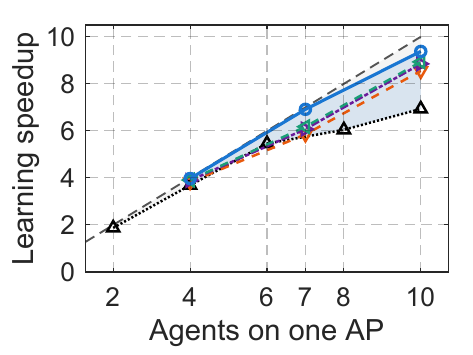}}\hfill
\subfloat[Recovery]{\includegraphics[width=0.245\textwidth]{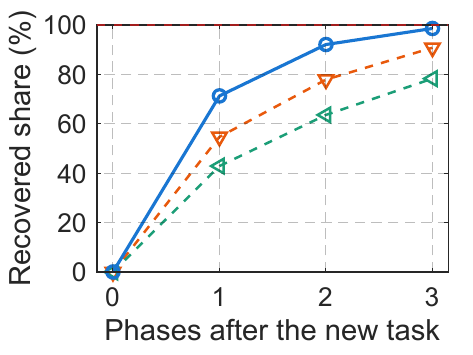}}
\caption{The learning loop under \sys (office channel). (a), (b) Success rate over seven phases in which
terminals join and leave; (c) group speedup against group size; (d) learning speed recovered after a new task
joins.}
\label{fig:dynamics}
\end{figure*}

Table~\ref{tab:main} gives the comparison. Under FIFO, ten agents learn only as fast as \OvhSpeedFifo would
alone; under \sys, as fast as \OvhSpeedOurs. \sys thus recovers \RecOurs of the learning that the link costs,
against \RecBest for CEL rules, the strongest baseline, and it reaches \OptShare of the offline
optimum. Only the order of service at the AP differs between these runs, so at least
\RecOurs of the learning lost under FIFO is lost on the link. The times to target show which agent types gain.
FIFO slows GUI agents most, and \sys brings them to their target \GuiGainFifo sooner. The schedulers that serve
interaction first hold back the blocks of on-board VLA: CEL rules take
\CelVla{}\,min there, against \OursVla{}\,min under \sys, which is the fastest in the four columns of these two
types. Remote VLA and voice lose little under any scheduler that serves interaction first, and \sys ties with
the best of them, within \TieWorst. Every agent type learns at \OursShareMin or more of its solo speed, and
\sys shows no learning knee within ten agents. The frozen-price row isolates online learning: with the price
frozen after offline calibration, the same scheduler recovers \RecFrozen.

Fig.~\ref{fig:dynamics} shows what learning the price online buys. After a new task joins in (d), \sys recovers
\RecOursOne of its learning speed within one phase, against \RecHafsOne for the HAFS-style scheduler and
\RecFrozenOne for the frozen price, whose calibration predates the task. In (a) and (b), terminals join and
leave over seven equal phases of one 3\,h run, with 4, 6, 8, 10, 8, 6, and 4 online. \sys stays within \DynGapOurs
points of the solo references in every phase, and the HAFS-style scheduler trails by up to \DynGapHafs points.
In (c), $A(N)$ under \sys still reaches \DynShare of the ideal at ten agents.

The Rec.\ column shows the cost of each missing lever. CEL rules serve interaction first and move blocks in
bounded chunks, which holds the interaction p95 at \CelLat, but they order the blocks without a price and recover
\RecBest. The HAFS-style scheduler knows every frame deadline and orders bulk transfers by Johnson's rule;
deadlines without a price recover \RecHafs. Strict interaction priority frees the actions that GUI agents wait for and
recovers \RecInter, but it has neither lever for the blocks: its on-board VLA takes \InterVla{}\,min, longer
than the \FifoVla{}\,min of FIFO. Age of Model orders every item
by age and settles nothing at loop events. Its $A(10)$ of \AomATen is below the \FifoATen of FIFO, because age
cannot tell which item still has an event to meet. Recovering the lost learning needs both levers: a price that says what a late item
costs the learner, and the loop event at which that cost is settled.

Two meters bound what these gains cost interaction. The interaction p95 of \sys is \IntPNF, the lowest of the
schedulers in Table~\ref{tab:main}, below the \CelLat of CEL rules and the \InterLat of strict interaction priority, because
\sys also paces the uplink blocks that interaction items contend with. The guard
of Proposition~\ref{prop:guard} held in every run: all \GuardItems items that entered the guard band met their
deadlines.

\begin{table}[t]
\centering
\caption{Group speedup by mix and channel (three seeds). Ref is the group speedup of CEL rules, the strongest baseline in every combination, with ten agents. Cells at or above Ref in \textbf{bold}.}
\label{tab:iso}
\footnotesize
\setlength{\tabcolsep}{8pt}
\renewcommand{\arraystretch}{1.12}
\begin{tabular}{l|c|ccc}
\toprule
& & \multicolumn{3}{c}{\cellcolor{ScienceBg}\textbf{\sys{} with $N$ agents}} \\
\cmidrule(lr){3-5}
\textbf{Mix} & \textbf{Ref@10} & \textbf{4} & \textbf{7} & \textbf{10} \\
\midrule
GUI-heavy, Off. & 8.85 & 4.00 & 6.93 & \textbf{9.44} \\
Balanced, Off. & 8.82 & 3.98 & 6.92 & \textbf{9.37} \\
Embodied-heavy, Off. & 8.62 & 3.91 & 6.83 & \textbf{9.24} \\
GUI-heavy, BG & 8.02 & 3.75 & 6.38 & \textbf{8.68} \\
Balanced, BG & 7.82 & 3.71 & 6.34 & \textbf{8.44} \\
Embodied-heavy, BG & 7.45 & 3.63 & 6.25 & \textbf{8.12} \\
\bottomrule
\end{tabular}
\end{table}

Table~\ref{tab:iso} restates the comparison by mix and channel. With ten agents, \sys reaches $A(10)$ between
\IsoTenLow and \IsoTenHigh across the three mixes and two channels, against \IsoRef for CEL rules, a lead of
about \IsoLead in every combination. Background traffic lowers both by \IsoDropRange and
leaves the lead in place. Smaller groups keep the same pace, with \IsoSeven at seven agents and \IsoFour at four.
The operating rule is simple: admit agents of any of these mixes up to ten per AP, and they still learn, on
average, at \IsoShareOff or more of their solo speed in the office channel and \IsoShare or more with background
traffic. Fig.~\ref{fig:dynamics}(c) draws this
curve for the balanced group: $A(N)$ under \sys stays above every baseline at each size.

\subsection{Ablations and Conditions}
\label{sec:ablation}

\begin{table}[t]
\centering
\caption{Ablation (mixed group of ten, three seeds): group speedup $A(10)$ and interaction p95 (ms); Drop is the loss of $A(10)$ relative to full \sys{}.}
\label{tab:ablation}
\footnotesize
\setlength{\tabcolsep}{7pt}
\renewcommand{\arraystretch}{1.15}
\begin{tabular}{l|cc|c}
\toprule
\textbf{Variant} & $A(10)\,\uparrow$ & \textbf{p95}$\,\downarrow$ & \textbf{Drop} \\
\midrule
\rowcolor{crystalblue!18}
\sys{} (full) & \best{9.37\std{0.14}} & 32 & -- \\
\midrule
No loop-event hints & 9.23\std{0.10} & 34 & \mygreen{14}\gain{0.14} \\
\midrule
Uniform price & 8.98\std{0.36} & 45 & \mygreen{40}\gain{0.40} \\
\rowcolor{crystalblue!5}
No settlement at events & 8.88\std{0.42} & 45 & \mygreen{50}\gain{0.50} \\
\midrule
Price frozen offline & 8.87\std{0.12} & 49 & \mygreen{50}\gain{0.50} \\
\rowcolor{crystalblue!5}
Price ignores training stage & 9.10\std{0.41} & 36 & \mygreen{27}\gain{0.27} \\
\midrule
No guard band & 9.06\std{0.22} & 41 & \mygreen{32}\gain{0.32} \\
\rowcolor{crystalblue!5}
Fixed chunk size & 8.98\std{0.39} & 39 & \mygreen{39}\gain{0.39} \\
No push gate & 9.03\std{0.24} & 70 & \mygreen{35}\gain{0.35} \\
\bottomrule
\end{tabular}
\end{table}

\begin{table}[t]
\centering
\caption{Other conditions (three seeds): time to the target success (min) and interaction p95 (ms). Saved is the time \sys{} saves over CEL rules, the strongest baseline in every condition (\%).}
\label{tab:conditions}
\footnotesize
\setlength{\tabcolsep}{3.1pt}
\renewcommand{\arraystretch}{1.15}
\begin{tabular}{l|cc|cc|cc|c}
\toprule
& \multicolumn{2}{c|}{\textbf{FIFO / EDCA}} & \multicolumn{2}{c|}{\textbf{CEL rules}} & \multicolumn{2}{c|}{\textbf{\sys}} & \\
\cmidrule(lr){2-3}\cmidrule(lr){4-5}\cmidrule(lr){6-7}
\textbf{Condition} & \textbf{Time} & p95 & \textbf{Time} & p95 & \textbf{Time} & p95 & \textbf{Saved} \\
\midrule
Default & 59.5 & 355 & 52.3 & 38 & \textbf{47.6} & \textbf{32} & \mygreen{13}\gain{9.0} \\
Delta checkpoint & 58.7 & 375 & 52.6 & 40 & \textbf{49.6} & \textbf{34} & \mygreen{9}\gain{5.8} \\
Full checkpoint & 74.9 & 341 & 64.5 & 45 & \textbf{60.1} & \textbf{34} & \mygreen{10}\gain{6.8} \\
Large model & 80.1 & 338 & 70.5 & 58 & \textbf{58.7} & \textbf{48} & \mygreen{25}\gain{16.7} \\
Low SNR & 78.7 & 354 & 67.3 & 53 & \textbf{61.4} & \textbf{47} & \mygreen{13}\gain{8.8} \\
Dense interference & 82.8 & 349 & 69.2 & 47 & \textbf{56.3} & \textbf{40} & \mygreen{28}\gain{18.6} \\
High mobility & 74.5 & 348 & 62.7 & 51 & \textbf{55.6} & \textbf{47} & \mygreen{17}\gain{11.4} \\
Receiver-bound & 67.8 & 384 & 60.2 & 47 & \textbf{50.1} & \textbf{42} & \mygreen{25}\gain{16.8} \\
\bottomrule
\end{tabular}
\end{table}

Table~\ref{tab:ablation} removes one part of \sys at a time, and every variant loses group speedup. The two
terms of the cost come first. A uniform price keeps the grants, hints, chunks, and guard and only flattens the
price, which differs by up to \PriceSpread across flows and agent types (Fig.~\ref{fig:pricesrc}(a)); it costs
\AblUniform. Without the settlement at loop events, the price is a cost of age learned for each agent, the
strongest form of age-based scheduling; \sys then loses \AblEvents and falls to the level of the strongest
baseline. Each lever alone gives up most of the lead of \MainLead over that baseline. Learning the
price online is worth as much: freezing it offline costs \AblFrozen, and ignoring the training stage \AblStage.
Inferring the loop events from traffic, without the hints, costs only \AblHints. In the Decide step, a fixed
chunk size costs \AblChunk, and removing the guard band costs \AblGuard with the price intact, because the
interaction p95 rises from \AblLatFull to \AblLatGuard. Without the push gate, policy blocks go out while
interaction items wait: $A(10)$ drops by \AblGate and the interaction p95 rises to \AblLatGate.

The three tunable parameters are best at their defaults. Halving or doubling the guard threshold $\zeta$ lowers
$A(10)$ by at most \SensGuard, the chunk size by at most \SensChunk, and the step $\eta$ of the airtime price by at
most \SensStep. Every setting still reaches \SensFloor or more, above every baseline in Table~\ref{tab:main}.

Table~\ref{tab:conditions} repeats the comparison under seven other conditions. Three change the policy block
(only the weights changed since the last version, the whole action expert, a larger model), three the link (lower
transmit power, more co-channel traffic, transmit power varied over time as for a moving terminal), and one slows
decoding at the learner until frames queue there. The gain over FIFO grows on
harsher links: \sys cuts the time to target by \CondGainDefault on the default link and by \CondGainHarsh under
low signal-to-noise ratio (SNR), dense interference, and high mobility. Smaller policy blocks leave the
contention in place: with delta checkpoints, FIFO still takes \CondDeltaFifo{}\,min against \CondDeltaOurs{}\,min
for \sys. \sys is the fastest in every condition and holds the interaction p95 at \CondLatOurs, against
\CondLatBest for CEL rules. Its lead over CEL rules reaches \CondSaveHigh and is \CondSaveRecv when the learner is
receiver-bound, the case the receiver signals target.

The design carries over to mixes it was not tuned on. With every parameter frozen at the values tuned on the
balanced group, \sys reaches $A(10) = \MixGuiOurs$ on the GUI-heavy group and \MixEmbOurs on the embodied-heavy
group in the office channel, against \MixGuiRef and \MixEmbRef for CEL rules
(Table~\ref{tab:iso}). The inference-only control group shows where the gain comes from. Its link carries no
experience or policy blocks, so there is nothing to reorder: the group finishes its tasks in \InfOurs{}\,min
under \sys and \InfFifo{}\,min under FIFO.

\subsection{Scale}
\label{sec:scale}

\begin{table}[t]
\centering
\caption{Scale-up with emulated terminals (two seeds; $N{=}10$ is the testbed): share of interaction items that miss their deadline. Fewer is the reduction \sys{} delivers at $N{=}30$ (points); ms is the scheduler decision time per slot at $N{=}30$.}
\label{tab:scale}
\footnotesize
\setlength{\tabcolsep}{4.8pt}
\renewcommand{\arraystretch}{1.15}
\begin{tabular}{l|ccc|c|c}
\toprule
& \multicolumn{3}{c|}{\textbf{Deadline misses}$\,\downarrow$} & & \\
\cmidrule(lr){2-4}
\textbf{Policy} & $N{=}10$ & $N{=}20$ & $N{=}30$ & \textbf{Fewer} & \textbf{ms} \\
\midrule
FIFO / EDCA & 1.0\% & 10.1\% & 27.6\% & \mygreen{40}\gain{26.7} & 0.1 \\
HAFS-style & 0.5\% & 5.3\% & 13.0\% & \mygreen{18}\gain{12.1} & 0.5 \\
Frozen price & 0.4\% & 2.8\% & 8.1\% & \mygreen{11}\gain{7.1} & 0.3 \\
\rowcolor{crystalblue!10}
\textbf{\sys{} (Ours)} & \textbf{0.1\%} & \textbf{0.4\%} & \textbf{0.9\%} & -- & \textbf{0.2} \\
\bottomrule
\end{tabular}
\end{table}

We next load the AP with the traffic of more agents than the testbed holds. Additional Android emulators,
LIBERO instances, and simulated voice users on a Windows host and a MacBook add ten or twenty agents in the type
mix of the testbed group, and the agents of a host transmit through its network card. Table~\ref{tab:scale}
compares FIFO / EDCA, the HAFS-style scheduler, and the frozen price with \sys at $N = 10$,
20, and 30 agents.

A price calibrated once already misses fewer interaction deadlines in large groups: at $N = 30$, the frozen
price misses \ScaleMissFrozen of them, compared with \ScaleMissHafs for
the HAFS-style scheduler and \ScaleMissFifo for FIFO, because it sends the items that are due before blocks
still far from their loop events. No policy starves an agent: the Jain index of the agents'
learning speeds relative to solo is \JainLow--\JainHigh under all four at $N = 30$. \sys, which keeps updating the price, misses at most \ScaleMissOurs at any size and decides in
\DecideMs per slot at $N = 30$, less than half of what the HAFS-style scheduler needs. The gap grows with
density: \sys leads the frozen price by \ScaleGapTen, \ScaleGapTwenty, and \ScaleGapThirty points at
$N = 10$, 20, and 30. The more agents share the AP, the more the online update of the price matters.
\subsection{Overhead on the Testbed}
\label{sec:overhead}

\begin{table}[t]
\centering
\caption{Overhead on the testbed (mixed group of ten, three seeds): group speedup, interaction latency p50/p95 (ms), control-channel traffic (kB/s), and AP CPU load.}
\label{tab:overhead}
\footnotesize
\setlength{\tabcolsep}{5.5pt}
\renewcommand{\arraystretch}{1.15}
\begin{tabular}{l|c|c|c|c}
\toprule
\textbf{Policy} & $A(10)\,\uparrow$ & \textbf{p50/p95} & \textbf{Ctrl}$\,\downarrow$ & \textbf{CPU}$\,\downarrow$ \\
\midrule
FIFO / EDCA & 6.9 & 146\,/\,361 & 0.0 & 6\% \\
HAFS-style & 8.6 & 41\,/\,96 & 3.3 & 10\% \\
\rowcolor{crystalblue!10}
\textbf{\sys{} (Ours)} & \textbf{9.4} & \textbf{14\,/\,32} & \textbf{1.7} & \textbf{9\%} \\
\bottomrule
\end{tabular}
\end{table}

\begin{figure}[t]
\centering
\includegraphics[width=\columnwidth]{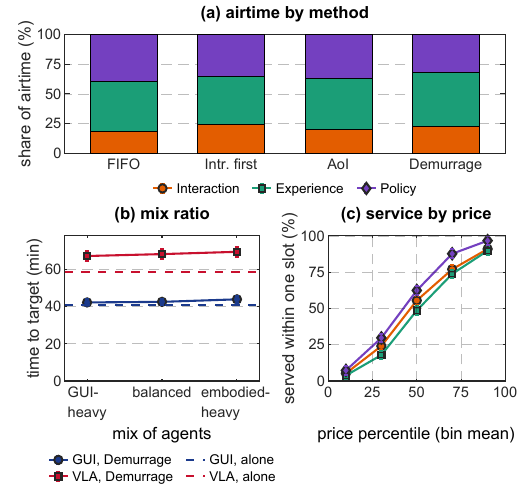}
\caption{Where the airtime goes in the mixed group of ten (seed means). In (b), dashed lines are the
same agents running alone; (c) groups the scheduled items into fifths by price.}
\label{fig:airtime}
\end{figure}

On the testbed, the gains of \sys cost little (\mbox{Table}~\ref{tab:overhead}). Fig.~\ref{fig:airtime} shows where
the airtime goes. Relative to FIFO, \sys moves \AirShift points of airtime from policy blocks to interaction
items and experience blocks in (a), and it keeps GUI agents and on-board VLA within \MixWorst of their solo
time to target across the three mixes of (b). Service follows the price in (c): in every flow, \ServedTop of
the items in the top fifth by price are served within one slot, against \ServedLow of those in the lowest
fifth. The scheduler is light: its control channel carries \OvhCtrl and the AP CPU load is
\OvhCpu, both below the HAFS-style scheduler (\OvhCtrlHafs, \OvhCpuHafs).

We close with a real arm. In the mixed group of ten, a Panthera-HT arm runs a tabletop pick-and-place task
with the on-board VLA policy of its terminal, which keeps learning the same task in simulation and receives a
policy push after every update, in three trials per scheduler.
Under FIFO, \ArmOntimeFifo of the \ArmPushFifo pushes reach the arm by the episode boundary they target, and
the arm places the object in \ArmSuccFifo of its episodes. Under \sys, \ArmOntimeOurs of \ArmPushOurs arrive in
time, and the arm succeeds in \ArmSuccOurs.

\section{Conclusion}
\label{sec:conclusion}

On a shared Wi-Fi AP, we found the learning knee: each agent beyond the \KneeLearnOrd adds less than
half of what it learns alone, while interaction still meets its deadlines with ten agents. The knee follows from the price
of delay: a second of waiting costs the usability that samples lose while the policy drifts, settled at the loop
event that the item must meet. This price predicts the knee and, with mean errors of \SpeedPredErr and \SlopePredErr, the group speedup and
the change in learning speed under injected delay. \sys schedules by this price at the AP:
it perceives slack and loop events, learns the price online, and decides the item, the chunk, and the policy
push by one index. Against \NumBaselines baselines on a testbed of \NumTerminals terminals, it recovers
\RecOurs of the learning that the link costs ten agents and reaches \OptShare of an offline optimum, with an
interaction p95 of \IntPNF. With up to 30 agents,
the added ones emulated, \sys misses at most \ScaleMissOurs of the interaction deadlines; on a real
arm, the policy pushes that arrive by their episode boundary rise from \ArmOntimeFifo under FIFO to
\ArmOntimeOurs. For a learning loop, the cost of delay is thus a price that the network can measure and schedule
by.

\ifCLASSOPTIONcompsoc
  \section*{Acknowledgments}
\else
  \section*{Acknowledgment}
\fi
This work was supported in part by the South Dakota
Board of Regents Competitive Research Grant (CRG) Program and in part by the South Dakota State University Research,
Scholarship and Creative Activity (RSCA) Challenge Fund.

This work used resources provided through allocation CIS261777 from the Advanced Cyberinfrastructure Coordination
Ecosystem: Services \& Support (ACCESS) program, which is supported by U.S. National Science Foundation grants \#2138259,
\#2138286, \#2138307, \#2137603, and \#2138296.

\bibliographystyle{IEEEtran}
\bibliography{bib/refs}

\end{document}